\documentclass[conference]{IEEEtran}
\usepackage{cite}
\usepackage{amsmath,amssymb,amsfonts}
\usepackage{booktabs}
\usepackage{graphicx}
\usepackage{xcolor}
\usepackage{tikz}
\usetikzlibrary{arrows.meta,positioning}
\usepackage{pgfplots}
\pgfplotsset{compat=1.18}
\usepackage{microtype}
\usepackage[hidelinks]{hyperref}
\newtheorem{proposition}{Proposition}
\newcommand{\cmpName}{\texttt{StridedTile-6L}}
\newcommand{\indName}{\texttt{IND-A}}
\newcommand{\ossDistinct}{45}
\newcommand{\ossTrivial}{30}
\newcommand{\ossDupRemoved}{25}
\newcommand{\axiN}{13}

\newcommand{\axiCoarseFamPct}{0.0}

\newcommand{\axiSvFamPct}{38.5}
\newcommand{\axiSvFamBins}{319}

\newcommand{\axiCaFamCov}{11.1}

\newcommand{\axiCaSelFamCov}{4.9}

\newcommand{\axiKrpFamBins}{19.5}

\newcommand{\axiCaSelSiteCov}{6.6}

\newcommand{\axiKrpSiteBins}{33}

\newcommand{\dmN}{21}

\newcommand{\dmSvFamBins}{232}

\newcommand{\dmCaFamCov}{1.6}

\newcommand{\dmKrpFamBins}{32}

\newcommand{\dmKrpSiteBins}{60}

\newcommand{\dtN}{11}

\newcommand{\dtCaFamCov}{3.7}

\newcommand{\caSpaceLo}{1.6}
\newcommand{\caSpaceHi}{11.1}
\newcommand{\axiKrpLo}{92.3}
\newcommand{\axiKrpHi}{100.0}

\newcommand{\dmKrpLo}{85.7}
\newcommand{\dmKrpHi}{100.0}

\newcommand{\dtKrpLo}{54.5}
\newcommand{\dtKrpHi}{63.6}
\newcommand{\dtSupport}{13}
\newcommand{\dtTrainBA}{4}
\newcommand{\dtStrainBA}{7}
\newcommand{\cmpConfigs}{1,346,816}
\newcommand{\cmpConfigsShort}{1.35M}
\newcommand{\cmpPhi}{185,089}
\newcommand{\cmpDefects}{750}
\newcommand{\cmpPerFam}{250}
\newcommand{\cmpNcat}{6}
\newcommand{\cmpNcnt}{9}
\newcommand{\cmpNlitCnt}{158}

\newcommand{\cmpNlitUsr}{13}
\newcommand{\cmpDensLo}{0.1}
\newcommand{\cmpDensHi}{15}

\newcommand{\cmpUserTwoDBins}{1,929}

\newcommand{\cmpUserTwoDMixS}{2.8}

\newcommand{\cmpCtxTwoDBins}{30,634}
\newcommand{\cmpCtxTwoDBinsK}{30.6K}

\newcommand{\cmpCtxTwoDMixS}{44.0}

\newcommand{\cmpExpertBins}{4,323}

\newcommand{\cmpExpertMixS}{44.8}

\newcommand{\cmpExpertUsrS}{91.2}

\newcommand{\cmpPbMinBins}{2,753}

\newcommand{\cmpPbMinMixS}{39.2}

\newcommand{\cmpPbMinUsrS}{86.8}

\newcommand{\cmpPbCoarseBins}{11,777}
\newcommand{\cmpPbCoarseBinsK}{11.8K}

\newcommand{\cmpPbCoarseMixS}{62.8}
\newcommand{\cmpPbCoarseMixH}{24.5}
\newcommand{\cmpPbCoarseUsrS}{96.4}

\newcommand{\cmpPbFineBins}{97,792}

\newcommand{\cmpPbFineMixS}{95.6}

\newcommand{\cmpUserBestMix}{44.8}
\newcommand{\cmpUserBestHMix}{6.4}

\newcommand{\cmpCtxTwoDOverCoarse}{2.6}
\newcommand{\cmpIdOverFine}{1.9}
\newcommand{\cmpExpertOverMin}{1.6}
\newcommand{\cmpIdUsrMiss}{0.8}
\newcommand{\cmpExpertCatMiss}{10.4}
\newcommand{\cmpSmallConfigs}{287K}
\newcommand{\cmpCfgScale}{4.7}

\newcommand{\cmpSatMinGrowth}{2.3}

\newcommand{\cmpSatCoarseGrowth}{2.7}

\newcommand{\cmpSatFineGrowth}{9.2}

\newcommand{\cmpSatIdGrowth}{7.5}
\newcommand{\indModes}{${\approx}30$}
\newcommand{\indBaseConfigs}{92,032}
\newcommand{\indScaleConfigs}{441,760}
\newcommand{\indScaleRatio}{4.8}
\newcommand{\indSimRuns}{35,174}
\newcommand{\indMinBase}{499}
\newcommand{\indMinScale}{503}
\newcommand{\indMinGrowth}{1.008}
\newcommand{\indCoarseBase}{1,422}
\newcommand{\indCoarseScale}{1,647}
\newcommand{\indCoarseGrowth}{1.16}
\newcommand{\indFineBase}{3,302}
\newcommand{\indFineScale}{3,988}
\newcommand{\indFineGrowth}{1.21}
\newcommand{\indLegacyCls}{22}
\newcommand{\indLegacyMissed}{477}
\newcommand{\indMinTotal}{499}
\newcommand{\indLegacyPct}{4.4}
\newcommand{\indBugOnePct}{15.3}
\newcommand{\indBugTwoPct}{17.3}
\newcommand{\indSigs}{9}

\newcommand{\indCartBins}{29,270}
\newcommand{\indCartSingle}{85.8}
\newcommand{\indPostFixRuns}{2,844}
\newcommand{\indFalseFails}{151}

\begin{document}

\title{What Does 100\% Functional Coverage Guarantee?\\Measuring and Achieving Closure Soundness in RTL Verification}

\author{\IEEEauthorblockN{Veni Mohan}
\IEEEauthorblockA{Google LLC, Mountain View, CA, USA\\
Email: venimohan@google.com}}

\maketitle

\begin{abstract}
Coverage closure is the signoff gate of RTL verification and, increasingly, the reward that LLM-driven stimulus generators optimize. Yet 100\% coverage says only that every bin was hit, not which bugs it guarantees to expose. We define \emph{closure soundness}: the fraction of faults for which a covergroup has a revealing bin, where every legal test exposes the fault. We derive bins from the map that determines hardware behavior: the \emph{compiler pullback} of register-level regimes when firmware lowers user descriptors, and \emph{kill-region partitioning} (KRP) of 2QBF robust-kill cubes when parameters reach RTL directly. On \ossDistinct{} deduplicated non-trivial mutants of three open-source modules, 1D covergroups guarantee none of the held-out \texttt{axi\_addr} faults; KRP guarantees \axiKrpLo--\axiKrpHi\% and \dmKrpLo--\dmKrpHi\% on two modules (\dtKrpLo--\dtKrpHi\% on the third) while partitioning the legal space; pinned covering arrays guarantee every fault but cover only \caSpaceLo--\caSpaceHi\%. On \cmpName{}, a synthetic tiling compiler with \cmpConfigsShort{} configurations and \cmpDefects{} random defects, a mechanical pullback guarantees \cmpPbCoarseMixS\% of mixed register defects in \cmpPbCoarseBinsK{} bins, versus at most \cmpUserBestMix\% for user-space crosses up to \cmpCtxTwoDBinsK{} bins. On an industrial block, both real bugs are mode-level and pullback bins grow only \indMinGrowth--\indFineGrowth$\times$ under \indScaleRatio$\times$ scale-out. We release all code and data.
\end{abstract}

\begin{IEEEkeywords}
Functional coverage, closure soundness, RTL verification, formal miters, compiler pullback, mutation analysis.
\end{IEEEkeywords}

\section{Introduction}
\label{sec:intro}

Functional verification signoff hinges on reaching 100\% coverage across SystemVerilog \texttt{covergroup} and \texttt{cross} models~\cite{ieee1800_2023,spear2012systemverilog,piziali2004functional}. Constrained-random regression managers~\cite{fine2003coverage} and, recently, LLM-based test generators~\cite{zhang2023llm4dv,ma2024verilogreader,yan2025assertllm} treat closing those bins as the definition of progress.

Yet 100\% coverage answers an \emph{occupancy} question (did some test land in every bin?), not a \emph{guarantee} question (which defects can no longer escape?). Testing theory settled long ago that closing a partition inspires confidence only if its subdomains are \emph{revealing}, i.e., every test inside a subdomain exposes the fault~\cite{goodenough1975toward,weyuker1980theories,hamlet1990partition,weyuker1991analyzing,inozemtseva2014coverage}. RTL teams nevertheless sign off on 1D range coverpoints, pairwise crosses, and crosses of user-visible tensor dimensions without asking what closing them guarantees. The question gains urgency as closure is automated: a plan that turns 100\% green while guaranteeing few faults is exactly the kind of proxy reward an optimizing agent can satisfy without doing the intended work. Two structural mechanisms produce such false closure:
\begin{itemize}
  \item \textbf{Free variables break pairwise crosses.} On the open-source \texttt{axi\_addr} burst-address unit, a \axiSvFamBins-bin pairwise SystemVerilog cross leaves two fields free in every bin, so an adversary closes it while guaranteeing only \axiSvFamPct\% of held-out mutants.
  \item \textbf{Hidden lowering breaks user-space crosses.} When firmware lowers user descriptors into control/status registers (CSRs), crosses of user dimensions split and merge hardware regimes irregularly. On our synthetic tiling compiler, every user-space cross up to \cmpCtxTwoDBins{} bins guarantees at most \cmpUserBestMix\% of randomly drawn register-level defects.
\end{itemize}

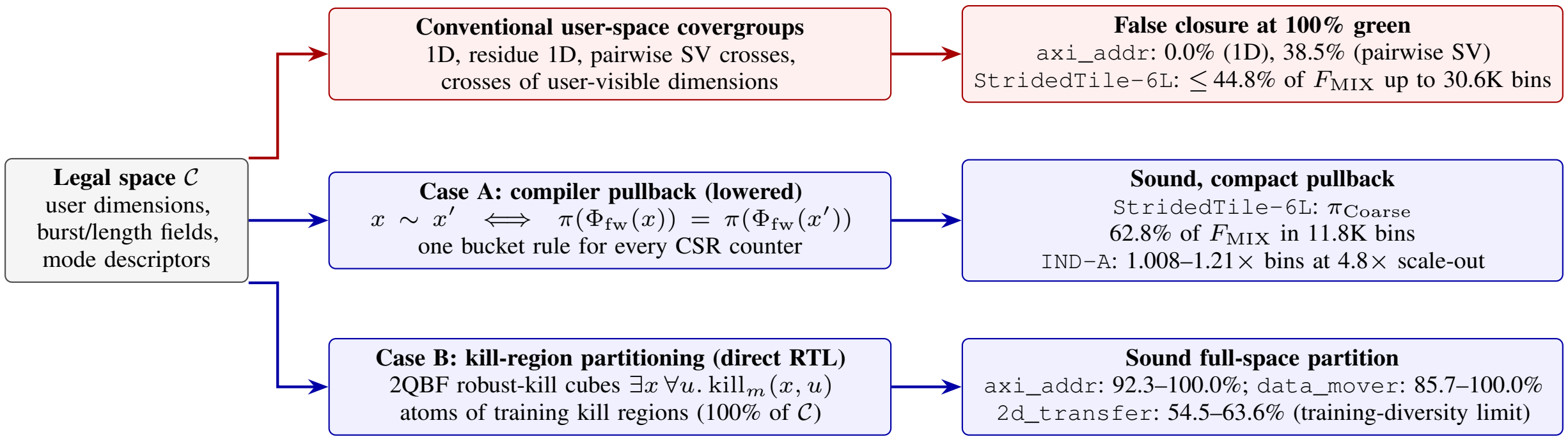
\begin{figure*}[t]
\centering
\begin{tikzpicture}[
  font=\scriptsize,
  box/.style={draw, rounded corners=2pt, align=center, inner sep=3pt, minimum height=9mm},
  bad/.style={box, fill=red!6, draw=red!65!black},
  good/.style={box, fill=blue!6, draw=blue!65!black},
  mid/.style={box, fill=gray!8, draw=gray!60!black},
  arr/.style={-{Stealth[length=2.1mm]}, thick}
]
\node[mid, text width=2.3cm] (user) at (0, 0) {\textbf{Legal space $\mathcal{C}$}\\user dimensions,\\burst/length fields,\\mode descriptors};
\node[bad, text width=5.6cm] (conv) at (5.0, 1.72) {\textbf{Conventional user-space covergroups}\\1D, residue 1D, pairwise SV crosses,\\crosses of user-visible dimensions};
\node[bad, text width=6.0cm] (badres) at (11.75, 1.72) {\textbf{False closure at 100\% green}\\\texttt{axi\_addr}: \axiCoarseFamPct\% (1D), \axiSvFamPct\% (pairwise SV)\\\cmpName: ${\le}\,$\cmpUserBestMix\% of $F_{\mathrm{MIX}}$ up to \cmpCtxTwoDBinsK{} bins};
\node[good, text width=5.6cm] (pb) at (5.0, 0.0) {\textbf{Case A: \mbox{compiler pullback} (lowered)}\\$x \sim x' \iff \pi(\Phi_{\mathrm{fw}}(x)) = \pi(\Phi_{\mathrm{fw}}(x'))$\\one bucket rule for every CSR counter};
\node[good, text width=6.0cm] (pbres) at (11.75, 0.0) {\textbf{Sound, compact \mbox{pullback}}\\\cmpName: $\pi_{\mathrm{Coarse}}$ \cmpPbCoarseMixS\% of $F_{\mathrm{MIX}}$ in \cmpPbCoarseBinsK{} bins\\\texttt{IND-A}: \indMinGrowth--\indFineGrowth$\times$ bins at \indScaleRatio$\times$ scale-out};
\node[good, text width=5.6cm] (krp) at (5.0, -1.72) {\textbf{Case B: kill-region partitioning (direct RTL)}\\2QBF robust-kill cubes $\exists x\,\forall u.\,\mathrm{kill}_m(x,u)$\\atoms of training kill regions (100\% of $\mathcal{C}$)};
\node[good, text width=6.0cm] (krpres) at (11.75, -1.72) {\textbf{Sound full-space partition}\\\texttt{axi\_addr}: \axiKrpLo--\axiKrpHi\%; \texttt{data\_mover}: \dmKrpLo--\dmKrpHi\%\\\texttt{2d\_transfer}: \dtKrpLo--\dtKrpHi\% (training-diversity limit)};
\draw[arr, red!65!black] (user.north east) -- ++(0.3,0) |- (conv.west);
\draw[arr, red!65!black] (conv.east) -- (badres.west);
\draw[arr, blue!65!black] (user.east) -- (pb.west);
\draw[arr, blue!65!black] (pb.east) -- (pbres.west);
\draw[arr, blue!65!black] (user.south east) -- ++(0.3,0) |- (krp.west);
\draw[arr, blue!65!black] (krp.east) -- (krpres.west);
\end{tikzpicture}
\caption{Map-aligned covergroups. Conventional covergroups bin user-facing inputs, leaving free variables or ignoring firmware lowering. Binning by the map that governs hardware behavior---the compiler pullback when firmware lowers parameters, kill-region partitioning when parameters reach RTL directly---yields revealing bins. On \texttt{IND-A} the two real bugs are mode-level, so a one-bin-per-mode model already closes them; the pullback's industrial benefit there is bounded growth under scale-out.}
\label{fig:overview}
\end{figure*}

\textbf{One principle, two instances.} A covergroup is sound and compact when its bins align with the map that governs hardware behavior (Fig.~\ref{fig:overview}): the \emph{compiler pullback} pulls CSR regimes back through the firmware lowering map $\Phi_{\mathrm{fw}}$, and \emph{kill-region partitioning} (KRP) splits the legal space into the Boolean atoms of formally extracted robust kill regions.

\textbf{Contributions.}
\begin{enumerate}
  \item We define closure soundness $S$ for covergroups via revealing subdomains, a support-gated variant for partially observed spaces, and a single homogeneity metric, and we characterize when pullback bins are sound (Proposition~\ref{prop:pullback}; Sections~\ref{sec:formal}--\ref{sec:method}).
  \item We give a mechanical pullback family whose levels differ only in one counter bucket rule, and an exact KRP flow built on 2QBF robust-vs.-fragile miters (Section~\ref{sec:method}).
  \item We measure exact soundness on deduplicated open-source mutants with paired tests, on a public synthetic compiler with \cmpDefects{} seeded random defects, and on an industrial block (Sections~\ref{sec:setup}--\ref{sec:pullback}).
  \item We release a standard-library Python artifact that reproduces every public table and figure and scores user-supplied covergroups.
\end{enumerate}

\section{Formalizing Closure Soundness}
\label{sec:formal}

Let $\mathcal{C}$ be the finite set of legal input configurations of a design under test and $\mathcal{F}$ a set of faults (bugs or non-equivalent mutants). The \emph{robust kill region} $K_f \subseteq \mathcal{C}$ of fault $f$ holds the configurations that expose $f$ at an observable output for every value of the unconstrained nuisance inputs (payload data, unmodeled state). A coverage model is a finite family $\mathcal{M} = \{B_1, \dots, B_m\}$ of non-empty bins $B_i \subseteq \mathcal{C}$; bins may overlap, as in a covergroup with several coverpoints. A regression $T \subseteq \mathcal{C}$ \emph{closes} $\mathcal{M}$ iff $T \cap B_i \neq \emptyset$ for all $i$.

\subsection{Closure Soundness and Support Gating}

Following~\cite{goodenough1975toward,weyuker1980theories}, bin $B_i$ is \emph{revealing} for $f$ iff $B_i \subseteq K_f$. If no bin is revealing, every $B_i$ contains a configuration $x_i \notin K_f$, and the adversarial regression $\{x_1, \dots, x_m\}$ closes $\mathcal{M}$ while missing $f$. Soundness is a worst-case guarantee, not a speed claim: on dense defects, uniform random testing at the same budget also finds most faults~\cite{chen1994relationship}.

\textbf{Definition 1 (Closure soundness).} \emph{The closure soundness of $\mathcal{M}$ on $\mathcal{F}$ is the fraction of faults caught by every regression that closes $\mathcal{M}$:}
\begin{equation}
  S(\mathcal{M}, \mathcal{F}) = \tfrac{1}{|\mathcal{F}|}\bigl|\{f \in \mathcal{F} : \exists B_i \in \mathcal{M},\; B_i \subseteq K_f\}\bigr|.
  \label{eq:soundness}
\end{equation}
$1 - S$ is the \emph{false-closure escape rate}.

\textbf{Definition 2 (Support-gated soundness).} \emph{When only a sample $\mathcal{O} \subset \mathcal{C}$ is observed (e.g., simulated runs), bin $B_i$ is revealing at support $k$ for $f$ iff $|B_i \cap \mathcal{O}| \ge k$ and $B_i \cap \mathcal{O} \subseteq K_f$; $\mathrm{WC}_{\ge k}$ is the resulting fraction of faults.}

On exhaustive domains ($\mathcal{O} = \mathcal{C}$) there is no sampling error, so we report $S = \mathrm{WC}_{\ge 1}$; $k > 1$ is used only on the partially simulated industrial block, where it discounts bins that a single run happens to make look revealing.

\subsection{Companion Metrics}

Soundness alone can be gamed by a few tiny bins that ignore most of $\mathcal{C}$, so we report two companion metrics.
\textbf{Legal-space coverage} $\mathrm{Cov}(\mathcal{M}) = |\bigcup_i B_i| / |\mathcal{C}|$ separates partitions ($\mathrm{Cov} = 100\%$) from lists of pinned tests.
\textbf{Touch homogeneity} measures how cleanly bins respect fault boundaries. For fault $f$ let $\mathcal{T}_f = \{B \in \mathcal{M} : B \cap K_f \neq \emptyset\}$ be the bins it touches; then
\begin{equation}
  H_{\mathrm{touch}}(f) = \bigl|\{B \in \mathcal{T}_f : B \subseteq K_f\}\bigr| \,/\, |\mathcal{T}_f|,
  \label{eq:htouch}
\end{equation}
with $H_{\mathrm{touch}}(f) = 0$ if $\mathcal{T}_f = \emptyset$, and $H_{\mathrm{touch}}(\mathcal{M}, \mathcal{F})$ is its mean over faults. $H_{\mathrm{touch}}(f) = 1$ iff $K_f$ is a union of bins. All tables use this one definition.

\subsection{Why Pairwise Crosses and Blind Pinning Fail}

A pairwise cross over $d$ fields fixes two fields per bin and leaves $d-2$ free: whenever a fault needs a three-way interaction (e.g., wrap burst, beat size, and address alignment), an adversary picks safe values for the free fields and closes every bin without triggering it. Pinning \emph{every} field, as in a covering array, removes free variables only when the pinned fields drive RTL directly, and it leaves most of $\mathcal{C}$ uncovered. When firmware sits between user descriptors and registers, even pinning all user dimensions leaves hardware regimes such as partial-tile tails and buffer wrap uncontrolled.

\section{Map-Aligned Covergroup Synthesis}
\label{sec:method}

Let $\Phi: \mathcal{C} \to \mathcal{Y}$ map legal configurations to the state that governs RTL execution. Any abstraction $\pi: \mathcal{Y} \to \mathcal{Z}$ induces a partition of $\mathcal{C}$ into the fibers of $\pi \circ \Phi$:
\begin{equation}
  x \sim_{\pi} x' \;\Longleftrightarrow\; \pi(\Phi(x)) = \pi(\Phi(x')).
  \label{eq:pullback}
\end{equation}
We instantiate (\ref{eq:pullback}) in two regimes.

\subsection{Case A: Compiler Pullback for Firmware-Lowered Blocks}

Accelerators, DMA engines, and layout converters expose compact user descriptors (shape, tile size, data format) that a driver or compiler lowers into flat CSRs: loop bounds, tail lengths, opcodes, bank and wrap controls. The lowering $\Phi_{\mathrm{fw}}$ uses ceiling division, remainders, and table lookups, so regular grids in user space split and merge hardware regimes irregularly. $\Phi_{\mathrm{fw}}$ is executable offline, without RTL simulation.

\begin{proposition}[Pullback soundness]\label{prop:pullback}
Suppose the RTL observes $x$ only through $y = \Phi_{\mathrm{fw}}(x)$, and the legal nuisance inputs depend on $x$ only through $y$. Then the kill region $K_f$ of every hardware-side fault $f$ is a union of $\Phi_{\mathrm{fw}}$-fibers. Hence for any $\pi$, if $K_f$ is a union of $(\pi \circ \Phi_{\mathrm{fw}})$-fibers, the pullback model (\ref{eq:pullback}) guarantees $f$ with $H_{\mathrm{touch}}(f) = 1$; in particular $\pi = \mathrm{id}$ attains $S = 1$ on every set of hardware-side faults.
\end{proposition}
\begin{IEEEproof}
If $x \in K_f$ and $\Phi_{\mathrm{fw}}(x') = \Phi_{\mathrm{fw}}(x)$, the RTL receives identical register values and the same set of nuisance inputs, so $x' \in K_f$. Each pullback bin is a $(\pi \circ \Phi_{\mathrm{fw}})$-fiber; if $K_f$ is a union of such fibers, every bin it touches lies inside it, and $K_f \neq \emptyset$ supplies at least one.
\end{IEEEproof}

Faults in $\Phi_{\mathrm{fw}}$ itself (compiler bugs) are outside the proposition's scope. Proposition~\ref{prop:pullback} turns pullback design into a budget question: $\pi = \mathrm{id}$ is sound but has one bin per distinct CSR tuple, and coarser projections save bins but stay sound only for faults whose kill regions their fibers resolve.

\textbf{A mechanical projection family.} We type every CSR field as \emph{categorical} (opcodes, selectors, enables, wrap flags) or \emph{counter} (loop bounds, tail lengths, bank counts). Each level keeps categorical fields exactly and maps every counter $c$ through one bucket function: $\pi_{\mathrm{Min}}$ uses $\min(c,1)$ (loop-active and zero tests), $\pi_{\mathrm{Coarse}}$ uses $\min(c,2)$, $\pi_{\mathrm{Fine}}$ uses the $\log_2$ bucket $\lceil \log_2 (c+1) \rceil$, and $\pi_{\mathrm{Id}}$ keeps $c$. The only design input is the field-type map; no level inspects any defect. Because loop-active flags, tail regimes, and wrap flags saturate once dimensions exceed tile and buffer sizes, coarse levels grow sublinearly as user dimensions scale.

\subsection{Case B: Kill-Region Partitioning for Direct-Parameter RTL}

When parameters feed RTL directly, we take the behavior-determining map to be the kill signature over training mutants $\mathcal{F}_{\mathrm{train}}$: $\Phi_{\mathrm{kill}}(x) = (\mathbf{1}[x \in K_m])_{m \in \mathcal{F}_{\mathrm{train}}}$. Two inputs share a bin iff they robustly kill the same training mutants.

\textbf{Stage 1: 2QBF robust-vs.-fragile miters.} For each mutant $m$ we build a miter of golden RTL $G(x,u)$ against mutated RTL $M_m(x,u)$ over configuration bits $x$ and nuisance inputs $u$ with Yosys~\cite{wolf2013yosys} (\texttt{write\_smt2 -stbv}). After an \texttt{equiv\_induct} pre-pass removes equivalent mutants, a Z3~\cite{demoura2008z3} CEGAR loop solves $\exists x\,\forall u.\; G(x,u) \neq M_m(x,u)$ and generalizes each witness into a prime cube verified for all $u$. Kills that depend on $u$ are \emph{fragile} and excluded from $K_m$, so $K_m$ contains no unsound point.

\textbf{Stage 2: exact bitset partitioning.} Each $K_m$ is an exact big-integer bitset over the projected legal space $\mathcal{C}_{\mathrm{proj}}$, a fixed per-module universe of configuration bits (all of them for \texttt{axi\_addr} and \texttt{data\_mover}; the bits referenced by any cube or legality guard for \texttt{2d\_transfer}). Starting from $\mathcal{C}_{\mathrm{proj}}$, we split every atom $a$ into $a \cap K_m$ and $a \setminus K_m$ for each \emph{training} mutant only; the atoms are computed over the bits referenced by training cubes and lifted as cylinders, which our artifact checks, so held-out cubes never influence the partition. The atoms form the coarsest partition that is homogeneous on $\mathcal{F}_{\mathrm{train}}$, cover 100\% of $\mathcal{C}_{\mathrm{proj}}$, need no manual predicates, and compile directly into covergroup bins. Exact bitsets scale to $|\mathcal{C}_{\mathrm{proj}}| \lesssim 10^6$.

\section{Experimental Setup}
\label{sec:setup}

\subsection{Open-Source RTL, Mutant Deduplication, and Holdouts}

\begin{table}[t]
\centering
\caption{Open-source RTL benchmarks and mutant accounting. LOC: lines of the analyzed RTL; Rob: robustly killable; Triv: killed by every legal input; Dup: identical kill region to a lower-numbered mutant; $N$: distinct non-trivial faults evaluated.}
\label{tab:oss_bench}
\setlength{\tabcolsep}{2.0pt}
\scriptsize
\begin{tabular}{@{}llrrrrrrrrr@{}}
\toprule
Module & Source & LOC & $|\mathcal{C}_{\mathrm{proj}}|$ & Mut & Eq & Frg & Rob & Triv & Dup & $N$ \\
\midrule
\texttt{axi\_addr} & Caliptra & 239 & 589,824 & 34 & 14 & 2 & 18 & 2 & 3 & \textbf{13} \\
\texttt{data\_mover} & ADI \texttt{axi\_dmac} & 175 & 10,240 & 47 & 4 & 0 & 43 & 10 & 12 & \textbf{21} \\
\texttt{2d\_transfer} & ADI \texttt{axi\_dmac} & 141 & 8,192 & 44 & 5 & 0 & 39 & 18 & 10 & \textbf{11} \\
\midrule
\textbf{Total} & & 555 & & 125 & 23 & 2 & 100 & 30 & 25 & \textbf{45} \\
\bottomrule
\end{tabular}
\end{table}

\begin{table*}[t]
\centering
\caption{Closure soundness on open-source RTL. Soundness is exact over all legal configurations; Wilson 95\% CIs and paired exact McNemar $p$-values (vs.\ KRP) reflect only the finite fault sample. $K$: the KRP bin count of the same split.}
\label{tab:oss_sound}
\setlength{\tabcolsep}{3.4pt}
\scriptsize
\begin{tabular}{@{}lcccccccc@{}}
\toprule
 & Bins & Cov.\ (\%) & \multicolumn{2}{c}{Operator-family holdout} & \multicolumn{2}{c}{5-fold site holdout} & $H_{\mathrm{touch}}$ (\%) & McNemar $p$ \\
\cmidrule(lr){4-5}\cmidrule(lr){6-7}
Model & (Fam / Site) & (Fam / Site) & $S$: $k/N$ (\%) & 95\% CI & $S$: $k/N$ (\%) & 95\% CI & (Fam / Site) & (Fam / Site) \\
\midrule
\multicolumn{9}{@{}l}{\textit{\texttt{axi\_addr} ($N=13$)}} \\
Coarse-1D & 15 & 100.0 & 0/13 (0.0) & [0,\,23] & 0/13 (0.0) & [0,\,23] & 0.0 / 0.0 & ${<}0.001$ / ${<}0.001$ \\
Residue-1D & 32 & 100.0 & 0/13 (0.0) & [0,\,23] & 0/13 (0.0) & [0,\,23] & 0.0 / 0.0 & ${<}0.001$ / ${<}0.001$ \\
Pairwise SV cross & 319 & 100.0 & 5/13 (38.5) & [18,\,64] & 5/13 (38.5) & [18,\,64] & 0.9 / 0.9 & 0.02 / 0.008 \\
Pairwise SV, train-sel.\ @$K$ & 19.5 / 33 & 100.0 & 4/13 (30.8) & [13,\,58] & 4/13 (30.8) & [13,\,58] & 15.0 / 17.8 & 0.008 / 0.004 \\
Pinned CA (2-wise) & 136 & 11.1 & 13/13 (100.0) & [77,\,100] & 13/13 (100.0) & [77,\,100] & 92.9 / 92.9 & 1 / 1 \\
Pinned CA, train-sel.\ @$K$ & 19.5 / 33 & 4.9 / 6.6 & 8/13 (61.5) & [36,\,82] & 9/13 (69.2) & [42,\,87] & 60.0 / 68.1 & 0.12 / 0.12 \\
\textbf{KRP (ours)} & 19.5 / 33 & 100.0 & \textbf{12/13 (92.3)} & [67,\,99] & \textbf{13/13 (100.0)} & [77,\,100] & 43.2 / 61.3 & --- \\
\midrule
\multicolumn{9}{@{}l}{\textit{\texttt{data\_mover} ($N=21$)}} \\
Coarse-1D & 20 & 100.0 & 7/21 (33.3) & [17,\,55] & 7/21 (33.3) & [17,\,55] & 6.9 / 6.9 & 0.003 / ${<}0.001$ \\
Residue-1D & 24 & 100.0 & 7/21 (33.3) & [17,\,55] & 7/21 (33.3) & [17,\,55] & 7.8 / 7.8 & 0.003 / ${<}0.001$ \\
Pairwise SV cross & 232 & 100.0 & 18/21 (85.7) & [65,\,95] & 18/21 (85.7) & [65,\,95] & 17.8 / 17.8 & 1 / 0.25 \\
Pairwise SV, train-sel.\ @$K$ & 32 / 60 & 100.0 & 15/21 (71.4) & [50,\,86] & 18/21 (85.7) & [65,\,95] & 30.4 / 31.7 & 0.38 / 0.25 \\
Pinned CA (2-wise) & 37 & 1.6 & 21/21 (100.0) & [85,\,100] & 21/21 (100.0) & [85,\,100] & 88.9 / 88.9 & 0.25 / 1 \\
Pinned CA, train-sel.\ @$K$ & 25 / 37 & 1.4 / 1.6 & 17/21 (81.0) & [60,\,92] & 21/21 (100.0) & [85,\,100] & 75.2 / 88.9 & 1 / 1 \\
\textbf{KRP (ours)} & 32 / 60 & 100.0 & \textbf{18/21 (85.7)} & [65,\,95] & \textbf{21/21 (100.0)} & [85,\,100] & 55.9 / 88.4 & --- \\
\midrule
\multicolumn{9}{@{}l}{\textit{\texttt{2d\_transfer} ($N=11$)}} \\
Coarse-1D & 25 & 100.0 & 5/11 (45.5) & [21,\,72] & 5/11 (45.5) & [21,\,72] & 4.1 / 4.1 & 1 / 0.50 \\
Residue-1D & 34 & 100.0 & 9/11 (81.8) & [52,\,95] & 9/11 (81.8) & [52,\,95] & 8.7 / 8.7 & 0.25 / 0.50 \\
Pairwise SV cross & 497 & 100.0 & 11/11 (100.0) & [74,\,100] & 11/11 (100.0) & [74,\,100] & 18.0 / 18.0 & 0.06 / 0.12 \\
Pairwise SV, train-sel.\ @$K$ & 18 / 38 & 100.0 & 9/11 (81.8) & [52,\,95] & 9/11 (81.8) & [52,\,95] & 43.0 / 54.2 & 0.25 / 0.50 \\
Pinned CA (2-wise) & 41 & 3.7 & 11/11 (100.0) & [74,\,100] & 11/11 (100.0) & [74,\,100] & 87.7 / 87.7 & 0.06 / 0.12 \\
Pinned CA, train-sel.\ @$K$ & 18 / 38 & 3.0 / 3.6 & 11/11 (100.0) & [74,\,100] & 11/11 (100.0) & [74,\,100] & 87.7 / 84.5 & 0.06 / 0.12 \\
\textbf{KRP (ours)} & 18 / 38 & 100.0 & \textbf{6/11 (54.5)} & [28,\,79] & \textbf{7/11 (63.6)} & [35,\,85] & 30.4 / 46.7 & --- \\
\bottomrule
\end{tabular}
\end{table*}

Table~\ref{tab:oss_bench} lists three open-source modules: \texttt{axi\_addr} (CHIPS Alliance Caliptra, derived from the wb2axip library), which computes AXI fixed/incrementing/wrapping next addresses, and two Analog Devices \texttt{axi\_dmac} modules, \texttt{data\_mover} and \texttt{2d\_transfer}. We generate 125 compile-clean single-site mutants in five operator families. Stage~1 finishes with no timeouts: 23 mutants are equivalent and 2 admit only fragile kills, leaving 100 robustly killable mutants, each cross-checked bit-exact against Icarus Verilog. Following the mutant-subsumption literature~\cite{ammann2014establishing,papadakis2016threats}, we then remove two sources of inflation. \ossTrivial{} robust mutants are \emph{trivial} (killed by every legal input, so any bin reveals them), and \ossDupRemoved{} more duplicate the kill region of another mutant. That leaves $N = \ossDistinct$ distinct non-trivial faults (\axiN, \dmN, \dtN). Each distinct $K_f$ inherits the fold and operator family of its lowest-numbered member, so no kill region appears on both sides of a split.

We evaluate under two protocols that test every distinct fault exactly once: \textbf{operator-family holdout} ($A \to B$, $B \to A$) and \textbf{5-fold site holdout}. We report exact $S$ with 95\% Wilson intervals~\cite{wilson1927probable}, $\mathrm{Cov}$, $H_{\mathrm{touch}}$, and paired exact McNemar tests~\cite{mcnemar1947note} against KRP. The intervals and tests treat distinct faults as exchangeable samples, which mutants of one module only approximate. Baselines are hand-written \textbf{Coarse-1D}; \textbf{Residue-1D} with fine residue sub-bins; the full \textbf{pairwise SV cross} of the Residue-1D bins; a greedy 2-wise \textbf{pinned covering array} (CA)~\cite{lei2008ipog,nie2011survey} whose rows pin every field; and training-selected subsets of the last two capped at KRP's bin count $K$.

\subsection{Synthetic Compiler Benchmark: \cmpName}

\cmpName{} is a self-contained tiling compiler that lowers eight user parameters (\texttt{layout}, \texttt{dst}, \texttt{dtype}, \texttt{tile\_h}, \texttt{tile\_w}, $H$, $W$, $C$; \cmpConfigs{} legal configurations) into the CSRs of a synthetic six-loop strided tiling engine. There are \cmpNcat{} categorical fields (\texttt{dst\_ext}, \texttt{fmt\_op}, \texttt{pack\_op}, \texttt{tail\_en}, \texttt{bank\_wrap}, \texttt{buf\_wrap}) and \cmpNcnt{} counters (\texttt{loop\_bounds[0..5]}, \texttt{tail\_len[0..1]}, \texttt{bank\_cnt}), with \cmpPhi{} distinct CSR tuples. The authors wrote both the lowering and the projection family. To avoid tuning one to the other, the projections are fixed by the field-type map, and defects are drawn at random, with a fixed seed, from mechanically enumerated literal vocabularies. Each population holds \cmpPerFam{} defects with density in [\cmpDensLo\%, \cmpDensHi\%] and distinct kill regions:
\begin{itemize}
  \item $F_{\mathrm{CAT}}$: conjunctions of 2--3 literals that $\pi_{\mathrm{Min}}$ resolves (categorical values, counter $=0$ or $\ge 1$);
  \item $F_{\mathrm{MIX}}$: 1--2 such literals plus one counter literal $c = v$ or $c \ge t$, with $v, t$ drawn from the observed values, that $\pi_{\mathrm{Min}}$ does not resolve (\cmpNlitCnt{} candidates);
  \item $F_{\mathrm{USR}}$: one CSR literal plus one of \cmpNlitUsr{} user-arithmetic predicates fixed a priori (e.g., $H \bmod \texttt{tile\_h} = 1$, $H = W$), mimicking compiler bugs that need not be functions of the CSRs.
\end{itemize}
$F_{\mathrm{CAT}}$ and $F_{\mathrm{MIX}}$ are hardware-side (Proposition~\ref{prop:pullback} applies); $F_{\mathrm{USR}}$ is not. User-space baselines range from 1D marginals to crosses of context with exact dimension pairs. They include an expert covergroup that crosses context with nine flags hand-derived from the lowering (multi-tile, remainder, unit-remainder, partial-beat, bank-wrap and buffer-wrap conditions).

\subsection{Industrial Block: \indName}

\indName{} is a production data-layout block of an industrial ASIC with \indModes{} operating modes, selected by firmware lowering of user tensor descriptors. Its base grid has \indBaseConfigs{} legal configurations. We audit \indSimRuns{} pre-fix RTL runs whose stimulus obeys the upstream credit-based flow control. They contain two real pre-silicon bugs, both confirmed and fixed by the RTL owners, with \indSigs{} failure signatures. $\pi_{\mathrm{Min}}$, $\pi_{\mathrm{Coarse}}$, and $\pi_{\mathrm{Fine}}$ are defined analogously over the block's CSRs. A pure-dimension sweep enlarges the space \indScaleRatio$\times$ (\indScaleConfigs{} configurations) without new modes; it is analyzed with the lowering only, not simulated.

\section{Open-Source RTL Results}
\label{sec:oss}

\begin{figure*}[t]
\centering
\begin{tikzpicture}
\begin{axis}[
  width=0.335\textwidth, height=3.8cm, xmode=log,
  xmin=4, xmax=900, ymin=-4, ymax=112,
  xtick={5,10,30,100,300}, xticklabels={5,10,30,100,300},
  ytick={0,25,50,75,100}, grid=major, grid style={dashed, gray!25},
  xlabel={Bins (log)},
  ylabel={Soundness $S$ (\%)},
  title={\texttt{axi\_addr} ($N=13$)},
  title style={font=\footnotesize\bfseries, yshift=-2pt},
  tick label style={font=\scriptsize}, label style={font=\scriptsize},
  legend to name=osslegend, legend columns=4,
  legend style={font=\scriptsize, draw=gray!50, /tikz/every even column/.append style={column sep=5pt}},
]
\addplot[only marks, mark=square*, mark size=2.2pt, color=gray!80!black] coordinates {(15.00,0.00)};
\addplot[only marks, mark=diamond*, mark size=2.6pt, color=orange!85!black] coordinates {(32.00,0.00)};
\addplot[only marks, mark=triangle*, mark size=2.8pt, color=red!75!black] coordinates {(319.00,38.46)};
\addplot[only marks, mark=triangle, mark size=2.8pt, thick, color=red!75!black] coordinates {(33.00,30.77)};
\addplot[only marks, mark=pentagon*, mark size=2.6pt, color=teal!80!black] coordinates {(136.00,100.00)};
\addplot[only marks, mark=pentagon, mark size=2.6pt, thick, color=teal!80!black] coordinates {(33.00,69.23)};
\addplot[only marks, mark=*, mark size=2.9pt, color=blue!80!black] coordinates {(33.00,100.00)};
\node[anchor=south east, font=\tiny, text=teal!75!black] at (axis cs:850,0) {CA covers 11.1\%};
\legend{Coarse-1D, Residue-1D, Pairwise SV, Pairwise SV @$K$, Pinned CA, Pinned CA @$K$, KRP (100\% space)}
\end{axis}
\end{tikzpicture}
\hfill
\begin{tikzpicture}
\begin{axis}[
  width=0.335\textwidth, height=3.8cm, xmode=log,
  xmin=4, xmax=900, ymin=-4, ymax=112,
  xtick={5,10,30,100,300}, xticklabels={5,10,30,100,300},
  ytick={0,25,50,75,100}, grid=major, grid style={dashed, gray!25},
  xlabel={Bins (log)},
  yticklabels={},
  title={\texttt{data\_mover} ($N=21$)},
  title style={font=\footnotesize\bfseries, yshift=-2pt},
  tick label style={font=\scriptsize}, label style={font=\scriptsize},
]
\addplot[only marks, mark=square*, mark size=2.2pt, color=gray!80!black] coordinates {(20.00,33.33)};
\addplot[only marks, mark=diamond*, mark size=2.6pt, color=orange!85!black] coordinates {(24.00,33.33)};
\addplot[only marks, mark=triangle*, mark size=2.8pt, color=red!75!black] coordinates {(232.00,85.71)};
\addplot[only marks, mark=triangle, mark size=2.8pt, thick, color=red!75!black] coordinates {(60.00,85.71)};
\addplot[only marks, mark=pentagon*, mark size=2.6pt, color=teal!80!black] coordinates {(34.16,100.00)};
\addplot[only marks, mark=pentagon, mark size=2.6pt, thick, color=teal!80!black] coordinates {(40.08,100.00)};
\addplot[only marks, mark=*, mark size=2.9pt, color=blue!80!black] coordinates {(60.00,100.00)};
\node[anchor=south east, font=\tiny, text=teal!75!black] at (axis cs:850,0) {CA covers 1.6\%};
\end{axis}
\end{tikzpicture}
\hfill
\begin{tikzpicture}
\begin{axis}[
  width=0.335\textwidth, height=3.8cm, xmode=log,
  xmin=4, xmax=900, ymin=-4, ymax=112,
  xtick={5,10,30,100,300}, xticklabels={5,10,30,100,300},
  ytick={0,25,50,75,100}, grid=major, grid style={dashed, gray!25},
  xlabel={Bins (log)},
  yticklabels={},
  title={\texttt{2d\_transfer} ($N=11$)},
  title style={font=\footnotesize\bfseries, yshift=-2pt},
  tick label style={font=\scriptsize}, label style={font=\scriptsize},
]
\addplot[only marks, mark=square*, mark size=2.2pt, color=gray!80!black] coordinates {(25.00,45.45)};
\addplot[only marks, mark=diamond*, mark size=2.6pt, color=orange!85!black] coordinates {(31.39,81.82)};
\addplot[only marks, mark=triangle*, mark size=2.8pt, color=red!75!black] coordinates {(497.00,100.00)};
\addplot[only marks, mark=triangle, mark size=2.8pt, thick, color=red!75!black] coordinates {(41.16,81.82)};
\addplot[only marks, mark=pentagon*, mark size=2.6pt, color=teal!80!black] coordinates {(37.85,100.00)};
\addplot[only marks, mark=pentagon, mark size=2.6pt, thick, color=teal!80!black] coordinates {(41.16,100.00)};
\addplot[only marks, mark=*, mark size=2.9pt, color=blue!80!black] coordinates {(38.00,63.64)};
\node[anchor=south east, font=\tiny, text=teal!75!black] at (axis cs:850,0) {CA covers 3.7\%};
\end{axis}
\end{tikzpicture}
\vspace{1pt}\\\ref{osslegend}
\caption{Closure soundness vs.\ bin count on deduplicated open-source mutants (5-fold site holdout; the operator-family holdout is in Table~\ref{tab:oss_sound}). Full pinned covering arrays reach high soundness only by pinning every field, covering \caSpaceLo--\caSpaceHi\% of the legal space; KRP partitions all of it. Coincident markers are offset horizontally by up to $\pm$8\% for visibility.}
\label{fig:oss}
\end{figure*}
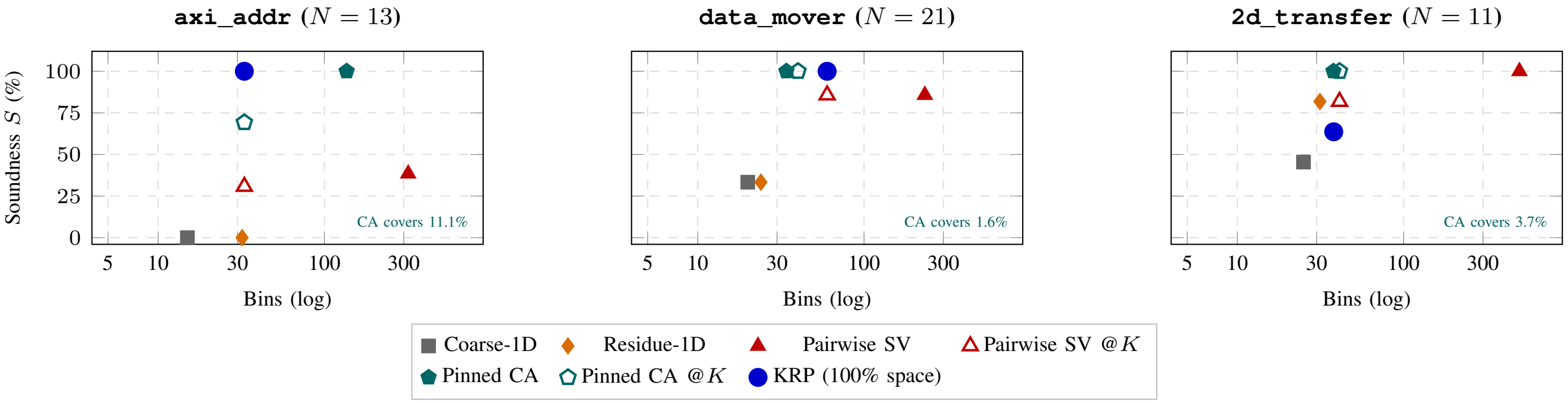

Table~\ref{tab:oss_sound} and Fig.~\ref{fig:oss} report exact soundness on the \ossDistinct{} distinct faults.

\textbf{1D marginals and pairwise crosses suffer false closure.} Once the two always-killed mutants are removed, \texttt{Coarse-1D} and \texttt{Residue-1D} guarantee none of the \axiN{} distinct \texttt{axi\_addr} faults under either protocol, and the \axiSvFamBins-bin pairwise cross guarantees only 5/13 (\axiSvFamPct\%): wrap-boundary and alignment faults need three or four fields at once, and every 2D bin leaves two free. On \texttt{data\_mover}, the 1D models guarantee 7/21 and the \dmSvFamBins-bin pairwise cross 18/21.

\textbf{KRP vs.\ pinned covering arrays.} The full pinned CA guarantees every distinct fault on all three modules without any mutant input, but it pins every field and covers only \axiCaFamCov\%, \dmCaFamCov\%, and \dtCaFamCov\% of the legal space, so closing it says nothing about the remaining configurations. KRP is the only full-space model with comparable soundness on two modules: it guarantees 12/13 and 13/13 \texttt{axi\_addr} faults with \axiKrpFamBins{} / \axiKrpSiteBins{} bins and 18/21 and 21/21 \texttt{data\_mover} faults with \dmKrpFamBins{} / \dmKrpSiteBins{} bins. Capped at the same bin count, the training-selected CA reaches 8/13 and 9/13 on \texttt{axi\_addr} while covering \axiCaSelFamCov--\axiCaSelSiteCov\% of the space; with only \axiN{} faults this gap is not significant (McNemar $p = 0.125$), and no KRP-vs.-matched-CA comparison reaches $p < 0.05$. KRP's advantage over the 1D models and over the full and matched-size pairwise crosses on \texttt{axi\_addr} is significant ($p \le 0.016$).

\textbf{Failure mode: training-fault diversity on \texttt{2d\_transfer}.} KRP guarantees only 6/11 and 7/11 faults, losing to the pinned CA and the full pairwise cross (both \dtN/\dtN) and to \texttt{Residue-1D} (9/11). Deduplication matters here: 8 robust mutants share a single kill region, and duplicate pairs straddle the family split, so counting them would credit KRP with faults it saw in training. In the $B \to A$ split, KRP trains on \dtTrainBA{} faults whose cubes reference only \dtStrainBA{} of the \dtSupport{} projected bits, so Stage~2 cannot split the stride and address bits that the held-out faults depend on: KRP is bounded by the diversity of its training faults.

\section{Compiler Pullback Results}
\label{sec:pullback}

\begin{table*}[t]
\centering
\caption{Exact closure soundness $S$ and touch homogeneity $H_{\mathrm{touch}}$ (\%) on \texttt{StridedTile-6L} over all 1,346,816 legal configurations ($\mathcal{O}=\mathcal{C}$, so $S=\mathrm{WC}_{\ge 1}$) for three seeded random defect populations of 250 defects each (median densities 2.60\%, 1.31\%, 3.80\%). Pullback levels differ only in one bucket function applied to every CSR counter.}
\label{tab:compiler}
\setlength{\tabcolsep}{4.2pt}
\scriptsize
\begin{tabular}{@{}lrcccccc@{}}
\toprule
 & & \multicolumn{2}{c}{$F_{\mathrm{CAT}}$: CSR regimes} & \multicolumn{2}{c}{$F_{\mathrm{MIX}}$: + counter value} & \multicolumn{2}{c}{$F_{\mathrm{USR}}$: compiler-like} \\
\cmidrule(lr){3-4}\cmidrule(lr){5-6}\cmidrule(lr){7-8}
Coverage model & Bins & $S$ & $H_{\mathrm{touch}}$ & $S$ & $H_{\mathrm{touch}}$ & $S$ & $H_{\mathrm{touch}}$ \\
\midrule
User 1D marginals (8 coverpoints) & 70 & 0.4 & 0.0 & 0.0 & 0.0 & 0.4 & 0.0 \\
Context only (\texttt{layout}$\times$\texttt{dst}$\times$\texttt{dtype}) & 25 & 2.0 & 2.0 & 0.0 & 0.0 & 0.0 & 0.0 \\
Context $\times$ each user dimension (5 crosses) & 1,449 & 25.6 & 4.3 & 6.0 & 0.7 & 24.4 & 1.5 \\
User 2D pairwise (all 28 field pairs) & 1,929 & 16.8 & 0.1 & 2.8 & 0.0 & 28.8 & 0.2 \\
User 3D triples (all 56, 3-level $H,W,C$) & 2,036 & 11.2 & 0.2 & 2.0 & 0.0 & 11.6 & 0.1 \\
Context $\times$ tile $\times$ 3-level $H,W,C$ & 9,300 & 57.2 & 14.8 & 41.2 & 6.4 & 40.0 & 11.4 \\
Context $\times$ exact dimension pairs (10 crosses) & 30,634 & 89.2 & 9.4 & 44.0 & 2.0 & 84.0 & 5.6 \\
Expert: context $\times$ 9 derived tail/wrap flags & 4,323 & 89.6 & 73.4 & 44.8 & 6.3 & 91.2 & 51.8 \\
\midrule
\textbf{Pullback} $\pi_{\mathrm{Min}}$: counters $\to \min(c,1)$ & 2,753 & 100.0 & 100.0 & 39.2 & 11.2 & 86.8 & 34.4 \\
\textbf{Pullback} $\pi_{\mathrm{Coarse}}$: counters $\to \min(c,2)$ & 11,777 & \textbf{100.0} & 100.0 & \textbf{62.8} & 24.5 & \textbf{96.4} & 43.1 \\
\textbf{Pullback} $\pi_{\mathrm{Fine}}$: counters $\to$ $\log_2$ bucket & 97,792 & 100.0 & 100.0 & 95.6 & 78.9 & 98.0 & 56.1 \\
\textbf{Pullback} $\pi_{\mathrm{Id}}$: all CSR values (Prop.~\ref{prop:pullback}) & 185,089 & 100.0 & 100.0 & 100.0 & 100.0 & 99.2 & 69.6 \\
\bottomrule
\end{tabular}
\end{table*}

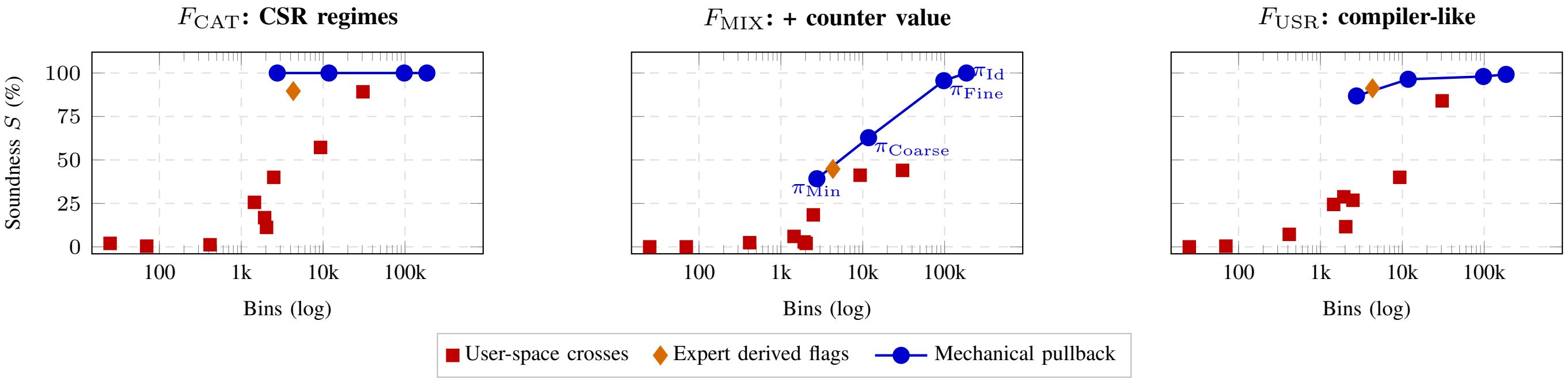
\begin{figure*}[t]
\centering
\begin{tikzpicture}
\begin{axis}[
  width=0.335\textwidth, height=3.9cm, xmode=log,
  xmin=15, xmax=900000, ymin=-4, ymax=112,
  xtick={100,1000,10000,100000}, xticklabels={100,1k,10k,100k},
  ytick={0,25,50,75,100}, grid=major, grid style={dashed, gray!25},
  xlabel={Bins (log)},
  ylabel={Soundness $S$ (\%)},
  title={$F_{\mathrm{CAT}}$: CSR regimes},
  title style={font=\footnotesize\bfseries, yshift=-2pt},
  tick label style={font=\scriptsize}, label style={font=\scriptsize},
  legend to name=cmplegend, legend columns=3,
  legend style={font=\scriptsize, draw=gray!50, /tikz/every even column/.append style={column sep=6pt}},
]
\addplot[only marks, mark=square*, mark size=2.0pt, color=red!75!black] coordinates {(70,0.40) (25,2.00) (416,1.20) (1449,25.60) (1929,16.80) (2036,11.20) (2492,40.00) (9300,57.20) (30634,89.20)};
\addplot[only marks, mark=diamond*, mark size=3.0pt, color=orange!85!black] coordinates {(4323,89.60)};
\addplot[thick, mark=*, mark size=2.4pt, color=blue!80!black] coordinates {(2753,100.00) (11777,100.00) (97792,100.00) (185089,100.00)};
\legend{User-space crosses, Expert derived flags, Mechanical pullback}
\end{axis}
\end{tikzpicture}
\hfill
\begin{tikzpicture}
\begin{axis}[
  width=0.335\textwidth, height=3.9cm, xmode=log,
  xmin=15, xmax=900000, ymin=-4, ymax=112,
  xtick={100,1000,10000,100000}, xticklabels={100,1k,10k,100k},
  ytick={0,25,50,75,100}, grid=major, grid style={dashed, gray!25},
  xlabel={Bins (log)},
  yticklabels={},
  title={$F_{\mathrm{MIX}}$: + counter value},
  title style={font=\footnotesize\bfseries, yshift=-2pt},
  tick label style={font=\scriptsize}, label style={font=\scriptsize},
]
\addplot[only marks, mark=square*, mark size=2.0pt, color=red!75!black] coordinates {(70,0.00) (25,0.00) (416,2.40) (1449,6.00) (1929,2.80) (2036,2.00) (2492,18.40) (9300,41.20) (30634,44.00)};
\addplot[only marks, mark=diamond*, mark size=3.0pt, color=orange!85!black] coordinates {(4323,44.80)};
\addplot[thick, mark=*, mark size=2.4pt, color=blue!80!black] coordinates {(2753,39.20) (11777,62.80) (97792,95.60) (185089,100.00)};
\node[anchor=north, font=\scriptsize, text=blue!80!black, inner sep=1.5pt] at (axis cs:2753,39.20) {$\pi_{\mathrm{Min}}$};
\node[anchor=north west, font=\scriptsize, text=blue!80!black, inner sep=1.5pt] at (axis cs:11777,62.80) {$\pi_{\mathrm{Coarse}}$};
\node[anchor=north west, font=\scriptsize, text=blue!80!black, inner sep=1.5pt] at (axis cs:97792,95.60) {$\pi_{\mathrm{Fine}}$};
\node[anchor=west, font=\scriptsize, text=blue!80!black, inner sep=1.5pt] at (axis cs:185089,100.00) {$\pi_{\mathrm{Id}}$};
\end{axis}
\end{tikzpicture}
\hfill
\begin{tikzpicture}
\begin{axis}[
  width=0.335\textwidth, height=3.9cm, xmode=log,
  xmin=15, xmax=900000, ymin=-4, ymax=112,
  xtick={100,1000,10000,100000}, xticklabels={100,1k,10k,100k},
  ytick={0,25,50,75,100}, grid=major, grid style={dashed, gray!25},
  xlabel={Bins (log)},
  yticklabels={},
  title={$F_{\mathrm{USR}}$: compiler-like},
  title style={font=\footnotesize\bfseries, yshift=-2pt},
  tick label style={font=\scriptsize}, label style={font=\scriptsize},
]
\addplot[only marks, mark=square*, mark size=2.0pt, color=red!75!black] coordinates {(70,0.40) (25,0.00) (416,7.20) (1449,24.40) (1929,28.80) (2036,11.60) (2492,26.80) (9300,40.00) (30634,84.00)};
\addplot[only marks, mark=diamond*, mark size=3.0pt, color=orange!85!black] coordinates {(4323,91.20)};
\addplot[thick, mark=*, mark size=2.4pt, color=blue!80!black] coordinates {(2753,86.80) (11777,96.40) (97792,98.00) (185089,99.20)};
\end{axis}
\end{tikzpicture}
\vspace{1pt}\\\ref{cmplegend}
\caption{Closure soundness vs.\ bins on \cmpName{} (exact over all \cmpConfigs{} legal configurations, \cmpPerFam{} random defects per panel). Red: nine user-space crosses from 25 to 30,634 bins; orange: an expert covergroup crossing context with hand-derived tail/remainder/wrap flags; blue: the mechanical pullback levels $\pi_{\mathrm{Min}}$, $\pi_{\mathrm{Coarse}}$, $\pi_{\mathrm{Fine}}$, $\pi_{\mathrm{Id}}$ (left to right). $\pi_{\mathrm{Id}}$ is sound for every hardware-side defect (Proposition~\ref{prop:pullback}); $\pi_{\mathrm{Coarse}}$ dominates every user-space model on all three populations.}
\label{fig:compiler}
\end{figure*}
\begin{table}[t]
\centering
\caption{Industrial block \texttt{IND-A}: bins on the base grid and under a pure-dimension \indScaleRatio$\times$ scale-out, and support-gated soundness on the two real pre-silicon bugs (their nine failure signatures in parentheses).}
\label{tab:industrial}
\setlength{\tabcolsep}{2.4pt}
\scriptsize
\begin{tabular}{@{}lrrcc@{}}
\toprule
Model & Base & \indScaleRatio$\times$ & Growth & $\mathrm{WC}_{\ge 10}$ \\
\midrule
Mode only (one bin per mode) & \indModes & \indModes & 1.00$\times$ & 2/2 (9/9) \\
Pullback $\pi_{\mathrm{Min}}$ & \indMinBase & \indMinScale & \indMinGrowth$\times$ & 2/2 (9/9) \\
Pullback $\pi_{\mathrm{Coarse}}$ & \indCoarseBase & \indCoarseScale & \indCoarseGrowth$\times$ & 2/2 (9/9) \\
Pullback $\pi_{\mathrm{Fine}}$ & \indFineBase & \indFineScale & \indFineGrowth$\times$ & 2/2 (9/9) \\
Context $\times$ all user dims & \indCartBins$^{a}$ & n/a$^{b}$ & n/a & 2/2 (9/9) \\
\bottomrule
\end{tabular}\\[2pt]
\parbox{\columnwidth}{\scriptsize $^{a}$Bins populated by the \indSimRuns{} simulated runs; \indCartSingle\% hold a single run. $^{b}$The scale-out sweep was not simulated, so populated-bin counts do not exist.}
\end{table}

\subsection{\cmpName: Random Defect Populations}

Table~\ref{tab:compiler} and Fig.~\ref{fig:compiler} score 14 coverage models over all \cmpConfigs{} configurations (two weaker user-space crosses appear only in the figure).

\textbf{User-space crosses miss most register-level defects.} 1D marginals and the context cross guarantee almost nothing. The pairwise cross of all 28 user-field pairs (\cmpUserTwoDBins{} bins) guarantees \cmpUserTwoDMixS\% of $F_{\mathrm{MIX}}$, and crossing context with every exact dimension pair (\cmpCtxTwoDBins{} bins) only \cmpCtxTwoDMixS\%, with $H_{\mathrm{touch}} \le \cmpUserBestHMix\%$. Low-order user crosses cannot see the remainder, tail, and wrap predicates that the lowering computes.

\textbf{The pullback family traces a soundness--budget frontier.} $\pi_{\mathrm{Min}}$ (\cmpPbMinBins{} bins) guarantees all of $F_{\mathrm{CAT}}$, as Proposition~\ref{prop:pullback} predicts, but only \cmpPbMinMixS\% of $F_{\mathrm{MIX}}$. $\pi_{\mathrm{Coarse}}$ (\cmpPbCoarseBins{} bins) guarantees \cmpPbCoarseMixS\% of $F_{\mathrm{MIX}}$ and \cmpPbCoarseUsrS\% of $F_{\mathrm{USR}}$. It dominates every user-space model on all three populations, including the context-by-dimension-pairs cross, which has \cmpCtxTwoDOverCoarse$\times$ more bins. $\pi_{\mathrm{Fine}}$ reaches \cmpPbFineMixS\% with \cmpPbFineBins{} bins, and $\pi_{\mathrm{Id}}$ is sound on every hardware-side defect with \cmpIdOverFine$\times$ more. Homogeneity follows the same order ($H_{\mathrm{touch}}$ on $F_{\mathrm{MIX}}$: \cmpPbCoarseMixH\% for $\pi_{\mathrm{Coarse}}$ vs.\ at most \cmpUserBestHMix\% for user crosses).

\textbf{An expert covergroup approaches $\pi_{\mathrm{Min}}$ only by re-deriving the lowering.} Crossing context with nine hand-derived tail and wrap flags (\cmpExpertBins{} bins, \cmpExpertOverMin$\times$ $\pi_{\mathrm{Min}}$) guarantees \cmpExpertMixS\% of $F_{\mathrm{MIX}}$ and \cmpExpertUsrS\% of $F_{\mathrm{USR}}$, comparable to $\pi_{\mathrm{Min}}$ (\cmpPbMinMixS\% and \cmpPbMinUsrS\%), but misses \cmpExpertCatMiss\% of $F_{\mathrm{CAT}}$. The pullback obtains these regimes mechanically, from the same lowering function that firmware already runs.

\textbf{Compiler-like defects and scaling.} On $F_{\mathrm{USR}}$ even $\pi_{\mathrm{Id}}$ misses \cmpIdUsrMiss\% of defects, because their kill regions are not unions of $\Phi_{\mathrm{fw}}$-fibers. Such defects lie outside Proposition~\ref{prop:pullback}, yet $\pi_{\mathrm{Coarse}}$ still guarantees \cmpPbCoarseUsrS\%. Scaling the domain \cmpCfgScale$\times$ (from \cmpSmallConfigs{} configurations) grows $\pi_{\mathrm{Min}}$ by \cmpSatMinGrowth$\times$ and $\pi_{\mathrm{Coarse}}$ by \cmpSatCoarseGrowth$\times$. $\pi_{\mathrm{Fine}}$ and $\pi_{\mathrm{Id}}$ grow by \cmpSatFineGrowth$\times$ and \cmpSatIdGrowth$\times$, because they resolve large counters.

\subsection{Industrial Audit: \indName}

Both real bugs are \emph{mode-level}: each occurs in specific operating modes, at densities of \indBugOnePct\% and \indBugTwoPct\% of the runs. A model with one bin per mode therefore already guarantees both bugs and all \indSigs{} signatures at $\mathrm{WC}_{\ge 10}$ (Table~\ref{tab:industrial}), as do the three pullback levels and the Cartesian cross of context with all user dimensions (\indCartBins{} populated bins, \indCartSingle\% of them holding one run). On this evidence the smallest sound model is the mode-only one; \indName{} does not discriminate among context-bearing models, so the multi-defect evidence for the pullback is the \cmpName{} study above.

The audit still yields two practical results. First, \emph{legacy plan coverage}: the legacy test plan exercised only \indLegacyCls{} of the \indMinTotal{} $\pi_{\mathrm{Min}}$ classes (\indLegacyPct\%), and both bugs lie entirely in the \indLegacyMissed{} unexercised classes, so that plan could have reached 100\% while missing both. Second, \emph{bounded growth}: under the \indScaleRatio$\times$ pure-dimension sweep, $\pi_{\mathrm{Min}}$ grows from \indMinBase{} to \indMinScale{} classes (\indMinGrowth$\times$), $\pi_{\mathrm{Coarse}}$ from \indCoarseBase{} to \indCoarseScale{} (\indCoarseGrowth$\times$), and $\pi_{\mathrm{Fine}}$ from \indFineBase{} to \indFineScale{} (\indFineGrowth$\times$), because loop-active flags, tail regimes, and buffer thresholds saturate. After the RTL fixes, all \indPostFixRuns{} credit-compliant $\pi_{\mathrm{Coarse}}$ runs pass.

\textbf{Protocol-fidelity lesson.} An early standalone harness drove valid/ready stimulus without modeling the upstream credit-based flow control. It held input valid high after credits were exhausted and reported \indFalseFails{} apparent stall failures. Because that stimulus is forbidden by the upstream protocol, we classify these failures as harness artifacts and exclude them; every defect statistic above comes from credit-compliant pre-fix runs. The post-fix pass result reflects the RTL fixes and is not evidence about these \indFalseFails{} failures. The corollary of Definition~1 is that \emph{closure soundness is only as faithful as the legality contract $\mathcal{C}$}: an over-permissive harness manufactures false defects just as an under-constrained covergroup conceals real ones.

\section{Discussion, Limitations, and Related Work}
\label{sec:limits}

\textbf{Implications for LLM- and RL-driven closure.} Coverage-driven agents optimize the plan they are given~\cite{fine2003coverage,zhang2023llm4dv}. A plan that is 100\% green with low $S$ is a proxy reward such an agent can satisfy without ever exercising a revealing configuration, a textbook case of reward hacking~\cite{amodei2016concrete}: on \texttt{axi\_addr}, Coarse-1D can be closed while guaranteeing none of the \axiN{} held-out faults. We suggest auditing $S$ and $H_{\mathrm{touch}}$ before an agent optimizes a plan, and rewarding agents for closing \emph{revealing} bins, weighted by $H_{\mathrm{touch}}$, rather than for raw occupancy. Kill regions or a pullback make both quantities cheap to compute, and our artifact exposes a standard-library \texttt{score(bins, kill\_regions)} function for this purpose.

\textbf{Limitations and threats to validity.}
(1) The compiler benchmark is synthetic and its random defects are predicates, not field bugs; the same authors wrote the lowering and the projection family, a risk we mitigate with mechanical projections and seeded random populations but cannot eliminate.
(2) Mutants of one module are not independent, and the distinct fault counts are small (e.g., $N = \dtN$ on \texttt{2d\_transfer}), so the intervals and $p$-values are indicative only.
(3) Exact bitset KRP needs $|\mathcal{C}_{\mathrm{proj}}| \lesssim 10^6$, and it cannot split configuration bits that no training mutant exercises.
(4) The industrial block contributes two real bugs, both mode-level, and its historical signoff logs were not audited, so the legacy result is a \emph{could have} statement.

\textbf{Related work.} Closure soundness adapts revealing subdomains and partition-testing analyses~\cite{goodenough1975toward,weyuker1980theories,hamlet1990partition,weyuker1991analyzing,chen1994relationship} and empirical coverage studies~\cite{inozemtseva2014coverage} to covergroups; the compiler pullback automates category partitioning~\cite{ostrand1988category} from an executable lowering rather than prose. Combinatorial testing~\cite{kuhn2004software,lei2008ipog,nie2011survey} is sound when every parameter is pinned but covers little of the space. Hardware coverage metrics~\cite{piziali2004functional,tasiran2001coverage,fallah1998occom} and mutation qualification~\cite{hampton2007leveraging} address observability and sensitivity rather than worst-case closure. Hardware fuzzers align coverage with hardware state, such as multiplexer selects~\cite{laeufer2018rfuzz}, registers~\cite{hur2021difuzzrtl}, and CSR transitions~\cite{canakci2023processorfuzz}, to \emph{guide} stimulus. We instead measure what \emph{closing} a covergroup guarantees and derive bins from the lowering map. Coverage-directed generation and LLM agents~\cite{fine2003coverage,zhang2023llm4dv,ma2024verilogreader,yan2025assertllm} close a given plan; closure soundness audits that plan first.

\section{Conclusion}
\label{sec:conclusion}

A 100\% covergroup guarantees detection only of the faults for which it has revealing bins. On open-source RTL, 1D covergroups guarantee none of the deduplicated held-out \texttt{axi\_addr} faults, and KRP guarantees \axiKrpLo--\axiKrpHi\% and \dmKrpLo--\dmKrpHi\% on two modules over the whole legal space while exposing its dependence on training-fault diversity on the third. On \cmpName{}, a mechanical pullback dominates every user-space cross at a fraction of the bins, and Proposition~\ref{prop:pullback} explains why the identity pullback is sound for every hardware-side defect. On an industrial block, the two real bugs are mode-level, while pullback classes stay nearly constant under scale-out.

\textbf{Artifact availability.} The standard-library Python artifact (kill-region dataset, both evaluators, \cmpName{}, and reproduction tests) is released under the Apache-2.0 license at \url{https://github.com/google/closure-soundness}.

\bibliographystyle{IEEEtran}
\bibliography{references}

\end{document}